\documentclass[prl,twocolumn,floatfix,showpacs ]{revtex4-1}
\UseRawInputEncoding
\usepackage{amsmath}
\usepackage{amssymb}
\usepackage{graphicx}
\usepackage{dcolumn}
\usepackage{bm}
\usepackage[colorlinks=true,linkcolor=blue,anchorcolor=blue, citecolor=cyan,urlcolor=cyan]{hyperref}
\usepackage[mathlines]{lineno}
\usepackage{ulem}
\usepackage{epstopdf}
\begin{document}
\title{Coexisting piezo-Hall and electro-Hall effects in a two-dimensional A-type tetragonal altermagnetic metal}
\author{San-Dong Guo}
\thanks{ sandongyuwang@163.com}
\affiliation{$^{1}$School of Electronic Engineering, Xi'an University of Posts and Telecommunications, Xi'an 710121, China}
\author{Ping Li}
\affiliation{$^{2}$State Key Laboratory for Mechanical Behavior of Materials, School of Materials Science and Engineering, Xi’an Jiaotong University, Xi’an, Shaanxi 710049, China}

\begin{abstract}
The intrinsic anomalous Hall conductivity (AHC) links transverse
charge transport to the Berry curvature of occupied electronic states,
providing a probe of magnetic symmetry and band topology in quantum
materials. Here, we show that the piezo-Hall and electro-Hall effects
can coexist in a two-dimensional A-type tetragonal altermagnetic metal
when either uniaxial strain or an out-of-plane electric field lifts
the symmetry-enforced cancellation of Berry curvature. A tight-binding model describes both perturbations within a unified
framework, in which their leading-order effects enter through a common
layer-odd potential. This
potential creates an energy difference between the antiparallel magnetic
layers and can yield a finite AHC while preserving exact spin
compensation at half filling. First-principles
calculations identify monolayer $\mathrm{Cr_2O}$ as a material
realization of both effects. Within a fixed magnetic domain, switching
the compression axis between $x$ and $y$ or reversing the electric
field reverses the sign of the AHC. These findings establish a common
symmetry mechanism for mechanical and electrical control of anomalous
Hall transport in two-dimensional A-type tetragonal altermagnets.
\end{abstract}
\maketitle
\textcolor[rgb]{0.00,0.00,1.00}{\textbf{Introduction.---}}
Magnetic materials play a central role in materials science and
condensed matter physics by providing a platform for studying
collective spin order and its coupling to electronic degrees of
freedom~\cite{anderson1952,tserkovnyak2005}. They also underpin
technologies such as data storage, magnetic sensing, and
spintronics~\cite{baibich1988,zutic2004,dieny2020}. In conventional
ferromagnets, parallel alignment of magnetic moments produces a
spontaneous net magnetization and exchange-split electronic bands.
In collinear $\mathcal{PT}$-symmetric antiferromagnets, combined
spatial inversion ($\mathcal{P}$) and time reversal ($\mathcal{T}$)
relate the oppositely oriented magnetic sublattices, enforcing zero
net magnetization and twofold band degeneracy at every crystal
momentum. Altermagnets extend this picture to compensated magnetic
orders with momentum-dependent spin splitting in the nonrelativistic
limit, in which oppositely polarized sublattices are related by
crystal rotations or mirror reflections~\cite{q2,q3,q4}. At appropriate electron
fillings, the magnetic moments of inequivalent sublattices can also
cancel exactly, giving rise to a fully compensated ferrimagnet with
zero net magnetization~\cite{q5,q6,q7,q8}. These unconventional magnetic states can be
understood within a broader symmetry framework, in which the
symmetries of the ordered state determine how magnetic compensation,
spin splitting, and macroscopic responses coexist~\cite{liu2026symmetry,li2026symmetry}.

Magnetic materials can host the anomalous Hall effect (AHE), which
links transverse charge transport to magnetic symmetry and electronic
band topology and provides an electrical means of reading magnetic
states in spintronic devices~\cite{nagaosa2010,wang2006}. In conventional
ferromagnets, the AHE
usually accompanies spontaneous magnetization, while its intrinsic
contribution originates from the Berry curvature of occupied
electronic states. A finite AHE, however, does not require a nonzero
net magnetization~\cite{q2,q22,q23,q24}. In altermagnets, momentum-dependent spin splitting
coexists with magnetic compensation, and spin-orbit coupling (SOC)
can generate a finite anomalous Hall conductivity (AHC) when the magnetic
symmetry permits a nonvanishing Berry-curvature integral. Fully
compensated ferrimagnets can likewise exhibit an AHE because the
magnetic moments of inequivalent sublattices can cancel while their
electronic structures retain a finite Hall response\cite{q5}. Within the
symmetry framework developed by Liu \textit{et al.}~\cite{liu2026symmetry},
spin-orbit magnetism provides the symmetry ingredient required
for an intrinsic AHE in magnetic materials.

The piezo-Hall and electro-Hall effects provide two routes to
inducing an anomalous Hall response through uniaxial strain and an
electric field~\cite{q10,q11,q12,q12-1}, respectively. Whether these two effects can coexist
in a single material, with either perturbation independently producing
a finite AHC, remains an important
question. Here, we show that such coexistence is possible in a
two-dimensional (2D) A-type tetragonal altermagnetic metal. For an
out-of-plane N\'eel vector and suitable magnetic symmetry, either
uniaxial strain or an out-of-plane electric field can lift the
symmetry-enforced cancellation of the occupied-state Berry curvature,
thereby allowing a finite AHC. We verify this proposal using a
tight-binding (TB) model and first-principles calculations for
monolayer $\mathrm{Cr_2O}$.

\begin{figure*}[t]
    \centering
    \includegraphics[width=0.95\textwidth]{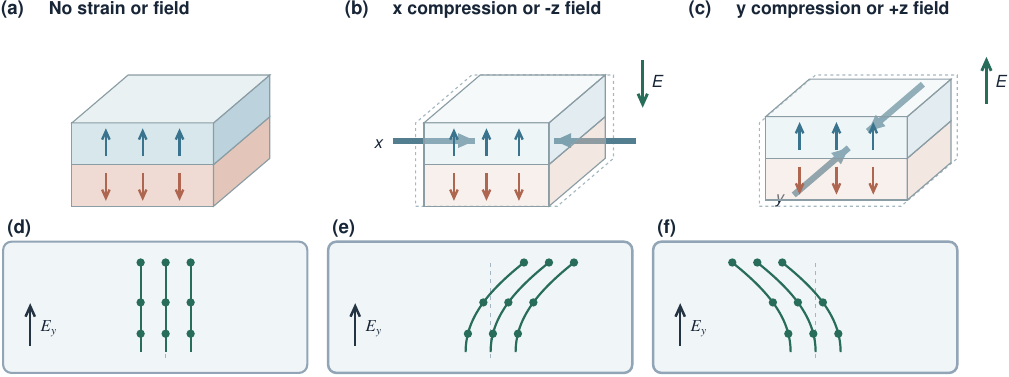}
   \caption{External-field control and anomalous Hall response in a 2D A-type tetragonal altermagnetic metal. (a) Zero-field reference. (b) Compression along $x$ or an electric field along $-z$. (c) Compression along $y$ or an electric field along $+z$. Inward arrows indicate uniaxial compression, green vertical arrows indicate the out-of-plane electric field, and blue and red arrows represent the antiparallel layer moments. (d)--(f) Corresponding top views of the transverse transport response to an in-plane probe field $E_y$ in (a)-(c). Opposite lateral deflections indicate opposite Hall responses (reversal of the AHC sign), whereas straight trajectories indicate a vanishing Hall response.}
\label{fig:mechanism}
   \end{figure*}

\textcolor[rgb]{0.00,0.00,1.00}{\textbf{Coexistence of piezo-Hall and electro-Hall effects.---}}
In the presence of SOC, the magnetic space
group (MSG) determines whether the in-plane intrinsic AHE is forbidden by symmetry~\cite{liu2026symmetry}. When allowed, the
AHC is governed by the
Brillouin-zone (BZ) integral of the occupied-state Berry curvature at
the chosen chemical potential and may still vanish~\cite{nagaosa2010,wang2006}. In the unperturbed state,
the MSG may enforce cancellation of the Berry-curvature contributions,
resulting in a vanishing AHC. Uniaxial
strain or an out-of-plane electric field can lower the symmetry and
remove this constraint, thereby allowing a finite AHC. The strain-induced Hall response
is termed the piezo-Hall effect, whereas the electric-field-induced
response is termed the electro-Hall effect. The two effects can
coexist when both perturbations lift the symmetry constraint that
suppresses the AHE in the unperturbed state.

In a 2D A-type tetragonal altermagnetic metal,
antiparallel magnetic layers can produce momentum-dependent spin splitting while
the total magnetization remains zero. If the MSG enforces cancellation
of the Berry curvature, the unperturbed system has no net AHC
[Fig.~\ref{fig:mechanism}(a,d)]. Uniaxial strain along $x$ makes the in-plane
directions inequivalent, whereas an out-of-plane electric field along $-z$ creates
a potential difference between the layers. When either perturbation
breaks the symmetry responsible for the cancellation, the resulting
changes in the bands and Berry curvature can yield a finite AHC
[Fig.~\ref{fig:mechanism}(b,e)]. Reversing the strain axis to $y$ or the
electric-field direction to $+z$ can reverse the relative band shifts and the
sign of the AHC [Fig.~\ref{fig:mechanism}(c,f)]. When applied
together, strain and electric field may reinforce or partially
compensate their contributions. Whether both effects occur, and their
magnitudes, depend on the MSG and electronic structure of the material.

We first use a TB model to show that the piezo-Hall and electro-Hall
effects can coexist within a common framework. We then use
first-principles calculations for monolayer
$\mathrm{Cr_2O}$ to test this proposal and assess the predictions of
the TB model. Details of the first-principles calculations are provided in the
Supplemental Material.

\begin{figure*}[t]
    \centering
    \includegraphics[width=0.95\textwidth]{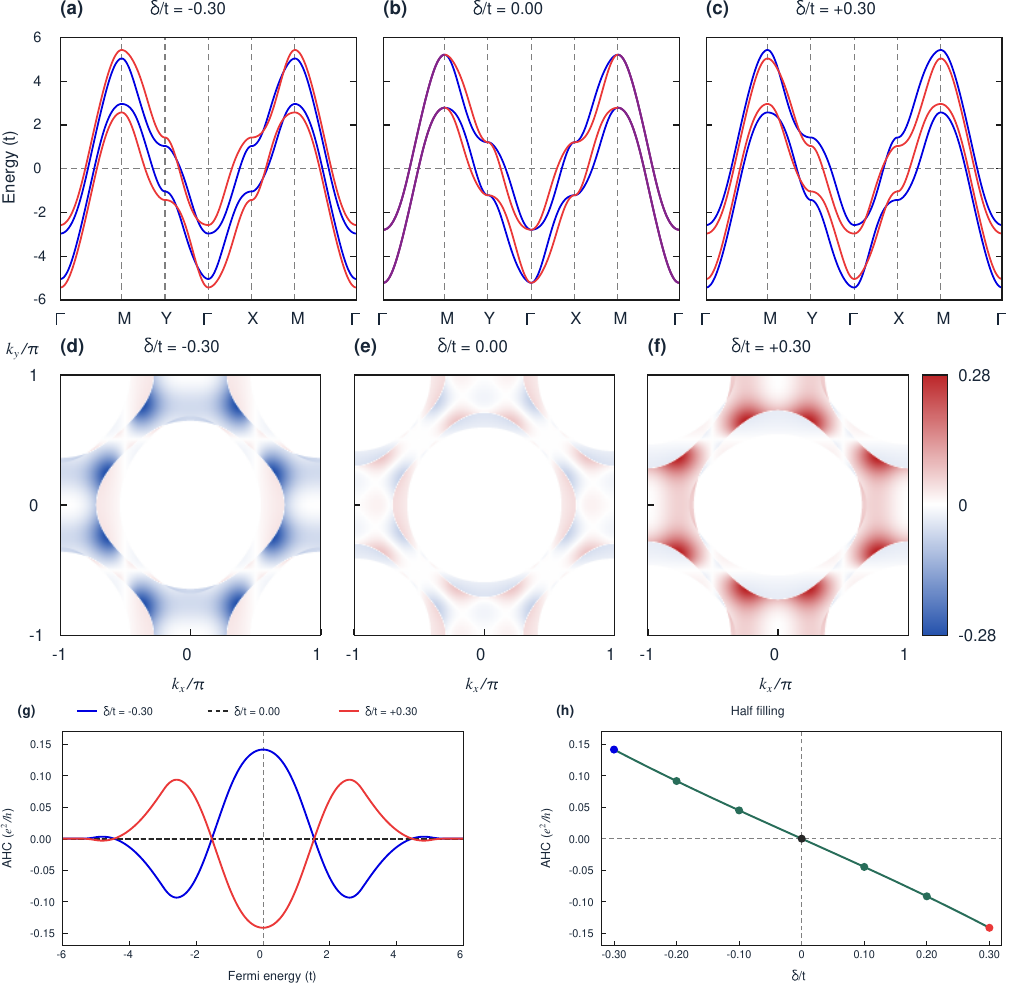}
   \caption{Energy band structure, Berry curvature and intrinsic Hall response for
$\delta/t=-0.30$, $0$, and $+0.30$.
(a)--(c) Spin-resolved bands along
$\Gamma$--$M$--$Y$--$\Gamma$--$X$--$M$--$\Gamma$.
Blue and red denote spin-up and spin-down bands, respectively, and purple
denotes spin-degenerate bands. The horizontal dashed line marks half filling. (d)--(f) Occupied-state Berry curvature at half filling, ordered
as in (a)--(c).
(g) Zero-temperature AHC as a function of Fermi energy, and  the vertical dashed
line marks half filling.
(h) Hall sheet conductivity versus $\delta/t$ at half filling.}
\label{fig:electronic_hall}
   \end{figure*}

\begin{figure*}[t]
    \includegraphics[width=0.95\textwidth]{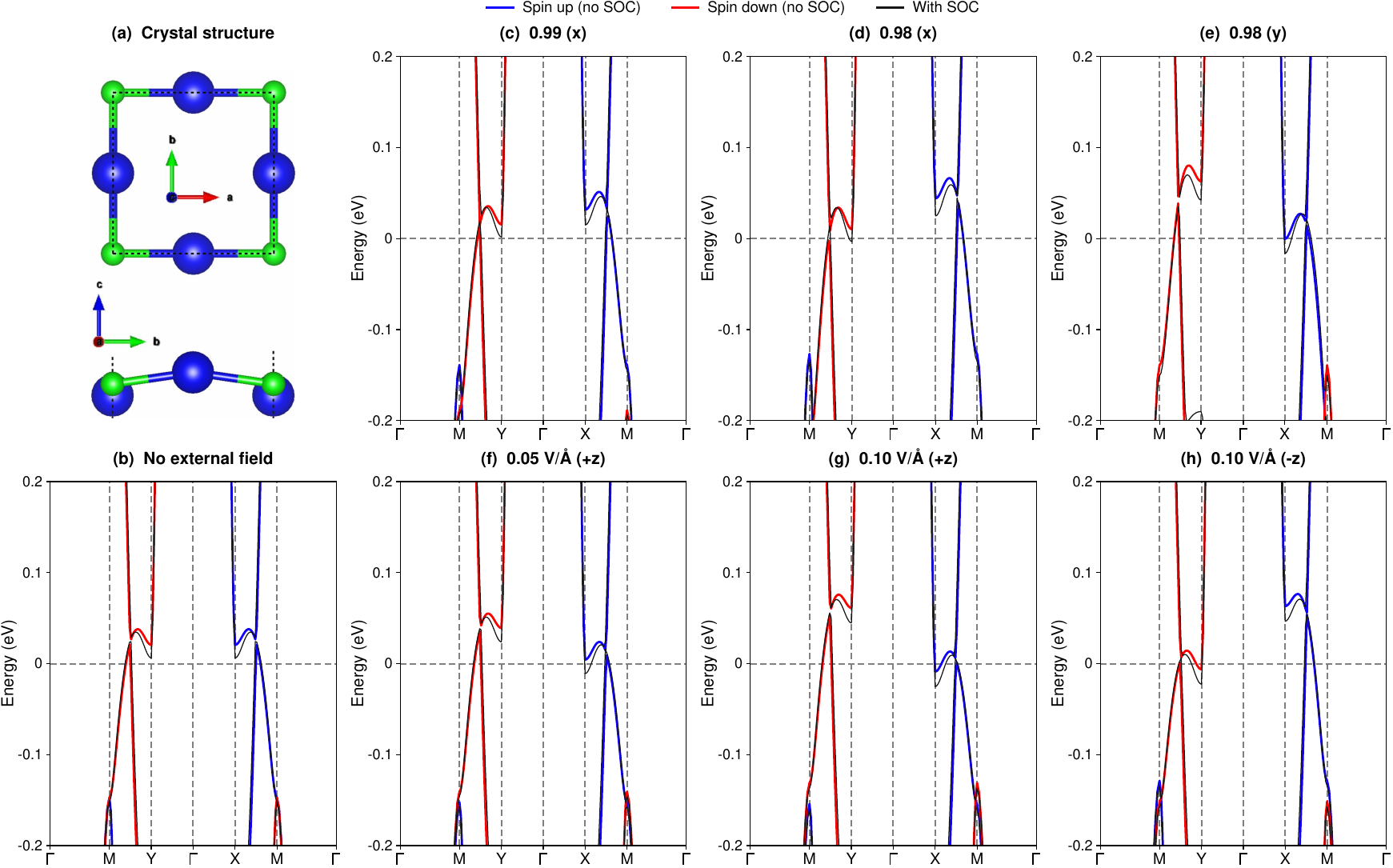}
    \caption{(Color online) For $\mathrm{Cr_2O}$, (a) crystal structure, with Cr and O atoms shown in blue and green,
respectively. (b--h) Band structures (b) without external fields,
(c,d) under uniaxial strain along $x$, (e) under uniaxial strain along $y$,
and under out-of-plane electric fields along (f,g) $+z$ and (h) $-z$.
Blue and red denote spin-up and spin-down bands without
SOC, respectively, and black denotes bands with SOC.} \label{band}
\end{figure*}

\textcolor[rgb]{0.00,0.00,1.00}{\textbf{Model verification.---}}
Altermagnets exhibit momentum-dependent spin splitting when
oppositely polarized sublattices are related by crystal symmetries
that do not enforce spin degeneracy~\cite{q2}. We consider a
2D tetragonal lattice with two
magnetic planes per unit cell. Each plane is ferromagnetic and
the planes are coupled antiparallel, forming A-type
antiferromagnetic (AFM) order. We choose a parent lattice in which
$S_{4z}$ exchanges the planes and no inversion or translation
relates them. The N\'eel vector is taken perpendicular to the
planes. We examine how a layer-odd perturbation converts this
altermagnet into a fully compensated ferrimagnetic metal capable of
supporting an anomalous Hall current.

We retain one effective orbital per magnetic plane. The Pauli matrices
$\boldsymbol{\tau}$ and $\boldsymbol{s}$ act on plane and spin
indices, respectively, with identity matrices $\tau_0$ and $s_0$.
In reduced momenta $k_x,k_y\in[-\pi,\pi)$,
\begin{align}
H={}&\epsilon_0\tau_0s_0+A\tau_x+(B+\delta)\tau_z
     +J\tau_zs_z+L\tau_ys_z,\\
\epsilon_0={}&-2t(\cos k_x+\cos k_y),\\
A={}&m+b(\cos 2k_x+\cos 2k_y),\\
B={}&t_d(\cos 2k_x-\cos 2k_y),\\
L={}&\lambda\sin k_x\sin k_y .
\end{align}
The exchange term $J\tau_zs_z$ imposes opposite exchange fields
on the two magnetic planes. The term $L\tau_y s_z$ represents an
effective SOC term that preserves $s_z$ and is even under time reversal.
Uniaxial strain and an out-of-plane electric field contribute to a common layer-odd energy,
\begin{align}
\delta&=\delta_\varepsilon+\delta_E,\label{eq:controls}\\
\delta_\varepsilon&=g(\varepsilon_{xx}-\varepsilon_{yy}),&
\delta_E&=p_{\mathrm{eff}}E_z .
\end{align}
The top plane has $\tau_z=+1$, so the top-to-bottom electron
energy difference contributed by this term is $2\delta$.
For an electrostatic potential $\phi=-E_z z$, the electron energy
is $-e\phi$, with $e>0$. For unscreened planes separated by $d$,
$p_{\mathrm{eff}}=ed/2$. Screening and hybridization can renormalize
this coefficient. With $g>0$, $x$-axis compression gives
$\delta_\varepsilon<0$. The strain difference, $E_z$, and $\tau_z$
all change sign under the parent $S_{4z}$ operation, allowing both
linear couplings.
We use $(m,b,t_d,J,\lambda)/t=(0.55,0.18,0.28,0.80,0.35)$.
We retain the common layer-odd potential at leading order.
The hopping energies are representative model parameters.

For spin $s=\pm1$, $H_s=\epsilon_0\tau_0
+\mathbf d_s\cdot\boldsymbol{\tau}$, with
$\mathbf d_s=(A,sL,B+\delta+sJ)$.
The branches are $E_{s\eta}=\epsilon_0+\eta|\mathbf d_s|$,
where $\eta=\pm1$. The squared radii differ by
$|\mathbf d_{+}|^2-|\mathbf d_{-}|^2=4J(B+\delta)$.
At $\delta=0$ and $\lambda=0$, the layer-exchanging rotoinversion
combined with spin reversal gives
$E_{s\eta}(\mathbf k)=E_{-s,\eta}(S_{4z}\mathbf k)$.
The term $B$ has the leading $d$-wave form
$-2t_d(k_x^2-k_y^2)$ near $\Gamma$ and vanishes on the diagonal.
A finite layer potential adds a constant contribution to the spin splitting
and removes the diagonal degeneracy. Accidental nodes can still
occur where $B+\delta=0$.
At $X=(\pi,0)$ and $Y=(0,\pi)$, the coefficients $\epsilon_0$, $A$,
$B$, and $L$ take the same values at the two points. The model
therefore retains identical eigenenergies at $X$ and $Y$ even for
finite $\delta$, although the dispersions near these points can differ.

The wave vector $\mathbf Q=(\pi,\pi)$ changes the sign of
$\epsilon_0$ and leaves $\mathbf d_s$ invariant. Thus
\begin{equation}
E_{s\eta}(\mathbf k+\mathbf Q)=-E_{s,-\eta}(\mathbf k).
\label{eq:pair}
\end{equation}
At $E_F=0$, each spin sector has one occupied state per unit cell
after BZ integration, and the total spin moment is
exactly zero. For each spin, the upper branch dips below zero
and the lower branch rises above zero for all sampled parameters.
A nonzero layer potential therefore produces a metal with inequivalent
magnetic planes and complete spin compensation.
Equation~\eqref{eq:pair} follows from the chosen hoppings.
Additional strain- or electric-field-dependent terms can change the spin balance
at fixed filling.

With the Berry connection
$\mathcal A=i\langle u|\nabla_{\mathbf k}u\rangle$,
the band curvature and zero-temperature Hall response are~\cite{xiao2010}
\begin{align}
\Omega^z_{s\eta}
&=-\frac{\eta}{2}
\frac{\mathbf d_s\cdot(\partial_{k_x}\mathbf d_s
\times\partial_{k_y}\mathbf d_s)}{|\mathbf d_s|^3},\\
\sigma_{xy}(E_F)
&=-\frac{e^2}{\hbar}\sum_{s,\eta}\int_{\rm BZ}
\frac{d^2k}{(2\pi)^2}\,
\Theta(E_F-E_{s\eta})\,\Omega^z_{s\eta}.
\label{eq:hall}
\end{align}
At $\delta=0$, $S_{4z}\mathcal T$ maps the two spin sectors
onto each other by an orientation-preserving in-plane operation
and reverses their Berry curvature. The occupied curvature
therefore cancels for every $E_F$. A finite $\delta$ breaks this
constraint. Equation~\eqref{eq:pair} and the opposite branch
curvatures also imply $\sigma_{xy}(E_F)=\sigma_{xy}(-E_F)$
in this model.

The zero-drive reference retains the diagonal spin degeneracy,
which is lifted by either finite drive [Fig.~\ref{fig:electronic_hall}(a)--(c)].
At $\delta=0$, the local occupied curvature can be nonzero,
but it is antisymmetric under $k_x\leftrightarrow k_y$ and
integrates to zero. Reversing $\delta$ interchanges the spin
spectra under $k_x\leftrightarrow k_y$. The occupied Berry curvature
satisfies
$\mathcal B_{-\delta}(k_x,k_y)=-\mathcal B_{\delta}(k_y,k_x)$
[Fig.~\ref{fig:electronic_hall}(d)--(f)]. Integrating gives opposite Hall conductivities
at half filling [Table~\ref{tab:results}]. The Hall curves are
opposite throughout the Fermi energy scan [Fig.~\ref{fig:electronic_hall}(g)].
At fixed half filling, the AHC changes sign with
$\delta$ [Fig.~\ref{fig:electronic_hall}(h)]. Both spin channels remain
metallic and equally occupied across the plotted drive range.

At fixed $\delta$ and filling, Eq.~\eqref{eq:controls} yields
identical bands, spin occupations, and Berry curvatures for
either drive. All reported observables coincide for pure
uniaxial strain with $\delta_\varepsilon=\delta$ and a pure electric
field with $\delta_E=\delta$. The two contributions can reinforce
or cancel each other. When $\delta_E=-\delta_\varepsilon$, the
Hamiltonian in this truncation recovers its undriven form.
In a material realization, strain can change directional hopping and crystal
geometry, while an electric field can change screening, orbital
hybridization, and SOC. Gate-induced charge
doping can also shift $E_F$ independently of the layer potential.

These results show that uniaxial strain and an out-of-plane electric
field can each drive an A-type altermagnet into a fully compensated
ferrimagnetic metallic state with finite AHC,
establishing the coexistence of piezo-Hall and electro-Hall effects
in the same system.

\begin{figure}[t]
    \centering
    \includegraphics[width=0.45\textwidth]{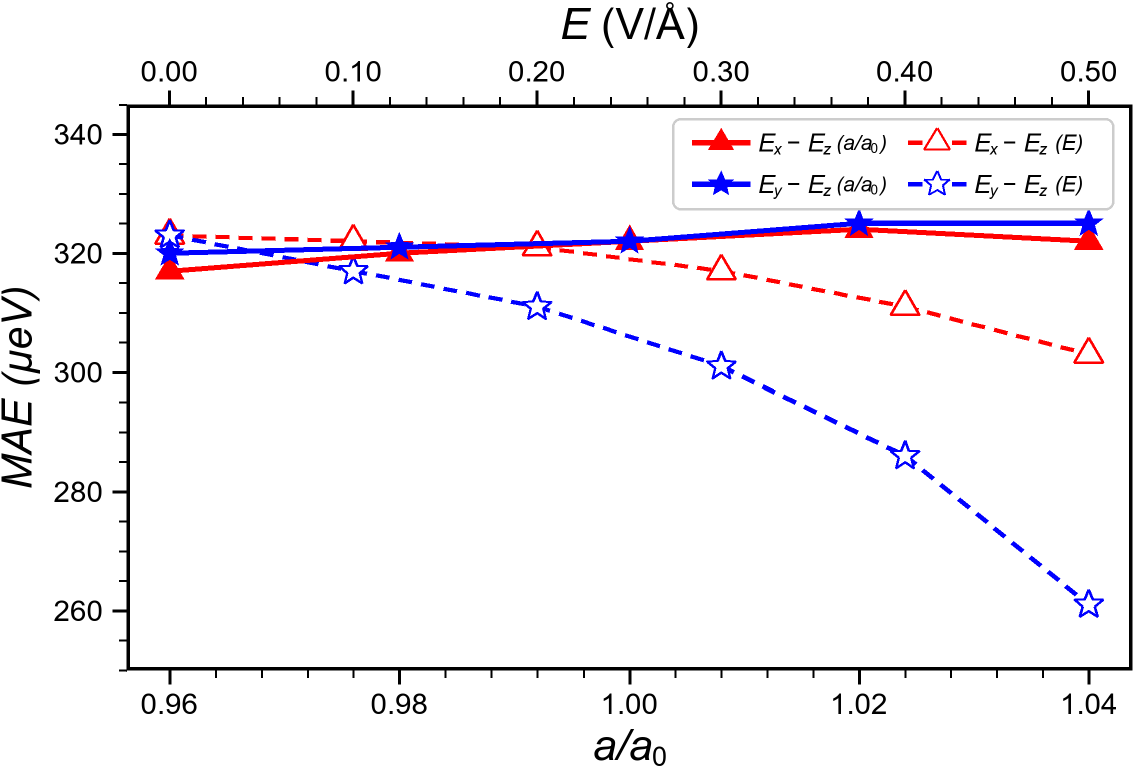}
    \caption{The MAE of $\mathrm{Cr_2O}$ as a function of the uniaxial-strain ratio $a/a_0$ and out-of-plane electric field $E$.}\label{mae}
   \end{figure}

\begin{table}[b]
\caption{Zone-center splitting within either branch and Hall sheet
conductivity at half filling. Each spin population is one per cell.}
\label{tab:results}
\begin{ruledtabular}
\begin{tabular}{rcc}
$\delta/t$ & $\Delta_\Gamma/t$ & $\sigma_{xy}/(e^2/h)$\\
\hline
$-0.30$ & $0.389$ & $0.14122$\\
$0$ & $0$ & $0$\\
$+0.30$ & $0.389$ & $-0.14122$\\
\end{tabular}
\end{ruledtabular}
\end{table}

\textcolor[rgb]{0.00,0.00,1.00}{\textbf{Material realization.---}}
$\mathrm{Cr_2O}$ has been predicted to be a stable 2D A-type tetragonal altermagnetic metal~\cite{cro,cro-1}. Its crystal structure is shown in Fig.~\ref{band}(a).
Monolayer $\mathrm{Cr_2O}$ consists of three atomic planes stacked in the
sequence Cr--O--Cr and crystallizes in the $P\bar{4}m2$ space group
(No.~115). Its lowest-energy magnetic configuration is the A-type
AFM state, which exhibits altermagnetic order.
The equilibrium in-plane lattice constants obtained using GGA+$U$ are
$a=b=3.91~\text{\AA}$.

The orientation of the ordered magnetic moments determines the MSG, which governs the symmetry of the macroscopic
physical response~\cite{yu2026findspingroup}. For out-of-plane magnetic moments, $\mathrm{Cr_2O}$ has the MSG
$P\bar{4}^{\prime}m^{\prime}2$, which forbids the in-plane AHE.
In the presence of SOC, the twofold rotation $C_{2,[110]}$ exchanges
the two Cr sublattices and reverses their out-of-plane moments,
leaving the magnetic structure invariant. It therefore enforces
$\Omega^z(k_x,k_y)=-\Omega^z(k_y,k_x)$ for the occupied-state Berry
curvature. The magnetic structure is also invariant under
$S_{4z}\mathcal{T}$, which exchanges the two sublattices and reverses
their moments. This antiunitary operation likewise relates states
with opposite out-of-plane Berry curvature. Either symmetry enforces
a vanishing BZ integral and hence $\sigma_{xy}=0$.

For a N\'eel vector along $y$, the MSG in the crystallographic
setting is $Pm^{\prime}m2^{\prime}$. More generally, in the presence
of SOC, the collinear A-type AFM state preserves
$C_{2z}\mathcal{T}$ for any strictly in-plane N\'eel vector.
This antiunitary symmetry leaves each in-plane momentum
$\mathbf{k}$ invariant and reverses the out-of-plane component
of the occupied-state Berry curvature. Consequently,
$\Omega^z(\mathbf{k})$ vanishes wherever it is defined, and the
intrinsic in-plane  $\sigma_{xy}$ is zero. Although
$C_{2z}\mathcal{T}$ permits $\sigma_{zx}$ and
$\sigma_{zy}$, only $\sigma_{xy}$ enters
the in-plane dc Hall response of an isolated monolayer.

For an out-of-plane N\'eel vector, uniaxial strain along either $x$
or $y$ breaks the diagonal twofold rotations and $S_{4z}\mathcal{T}$,
allowing a finite intrinsic AHC. The parent-phase rotation
$C_{2,[110]}$ maps the $x$-strained configuration onto the
$y$-strained configuration within the same magnetic domain and
reverses $\sigma_{xy}$. At the same chemical potential, equal
uniaxial strains under symmetry-equivalent transverse relaxation
conditions therefore satisfy
$\sigma_{xy}(\varepsilon_{xx})
=-\sigma_{xy}(\varepsilon_{yy})$.
An out-of-plane electric field likewise breaks the diagonal twofold
rotations and $S_{4z}\mathcal{T}$ for an out-of-plane N\'eel vector,
allowing a finite intrinsic AHC. The same parent-phase rotation
$C_{2,[110]}$ maps the configurations at $+E_z$ and $-E_z$ onto each
other within a fixed magnetic domain and reverses the Hall response.
Thus, at the same chemical potential,
$\sigma_{xy}(+E_z)=-\sigma_{xy}(-E_z)$.
For a strictly in-plane N\'eel vector, both uniaxial strain along
either crystal axis and an out-of-plane electric field are compatible
with $C_{2z}\mathcal{T}$. As long as the perturbed structure retains
this symmetry, $\sigma_{xy}$ remains zero.

We use first-principles calculations to investigate the piezo-Hall
and electro-Hall effects in monolayer $\mathrm{Cr_2O}$. The symmetry
analysis above shows that a finite intrinsic AHC under either
uniaxial strain or an out-of-plane electric field requires an
out-of-plane N\'eel vector. The magnetocrystalline anisotropy energy
(MAE) in Fig.~\ref{mae} shows that the out-of-plane orientation is
energetically favored over the in-plane orientations considered
throughout the strain and electric-field ranges studied. Previous
studies have established the stability of the antiparallel magnetic
configuration (altermagnetic ordering) under these perturbations~\cite{cro-1}.

Figures~\ref{band}(b)--(h) show the band structures calculated with
and without SOC for the unperturbed monolayer and under uniaxial
compression or an out-of-plane electric field. The strain ratios are
$0.99$ and $0.98$ for compression along $x$, and $0.98$ for
compression along $y$. The electric-field strengths are $0.05$ and
$0.10~\mathrm{V}/\text{\AA}$ along $+z$, and
$0.10~\mathrm{V}/\text{\AA}$ along $-z$.

In unperturbed monolayer $\mathrm{Cr_2O}$ without SOC, the diagonal
twofold rotation $C_{2,[110]}$ exchanges the two Cr sublattices.
Combined with an independent spin flip, it relates the spin-resolved
spectra through $E_{\uparrow}(k_x,k_y)=E_{\downarrow}(k_y,k_x)$.
The rotation $C_{2z}$ maps $\mathbf{k}$ to $-\mathbf{k}$ within each
spin channel. The spin splitting is therefore even under momentum
reversal and odd under interchange of $k_x$ and $k_y$, with
$k_x^2-k_y^2$ as its leading symmetry-allowed form near $\Gamma$.
These symmetry relations identify the unperturbed monolayer as a
$d$-wave altermagnet.

\begin{figure}[t]
    \centering
    \includegraphics[width=0.45\textwidth]{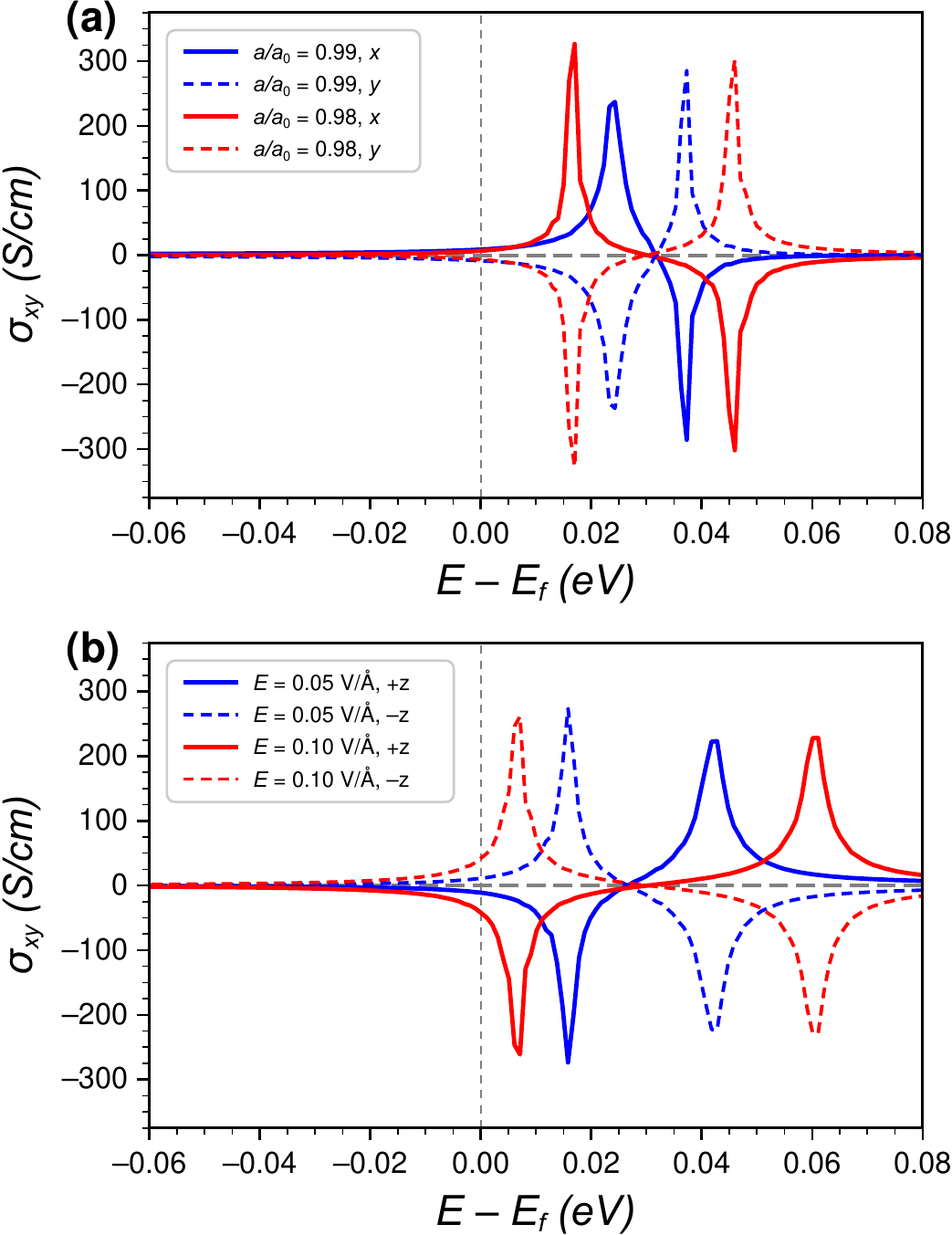}
    \caption{Intrinsic AHC of $\mathrm{Cr_2O}$ as a function of Fermi level for  uniaxial strain along $x$ or $y$ and out-of-plane electric fields along $+z$ or $-z$.}\label{ahc}
   \end{figure}

With SOC and an out-of-plane N\'eel vector, $C_{2,[110]}$ and
$C_{2z}$ remain symmetries of the magnetic structure. They impose
the same $d_{x^2-y^2}$ transformation properties on the out-of-plane
spin polarization and allow momentum-odd in-plane spin components.
The unperturbed monolayer exhibits semimetallic behavior both with
and without SOC.

Uniaxial compression lifts the equivalence of the low-energy bands
near $X$ and $Y$. Switching the compression axis from $x$ to $y$
at the same strain magnitude reverses their relative energy ordering
[Fig.~\ref{band}(c)--(e)]. Reversing the out-of-plane electric field
at fixed magnitude likewise reverses the band ordering
[Fig.~\ref{band}(f)--(h)]. For the magnetic domain considered,
compression along $x$ and a field along $-z$ both shift the low-energy
bands near $X$ upward relative to their counterparts near $Y$.
Compression along $y$ and a field along $+z$ produce the reverse
ordering. These trends persist with SOC, and bands cross the Fermi
level in all configurations shown.

Both perturbations make the two antiparallel Cr sublattices
inequivalent, allowing an $s$-wave component of the spin splitting
in addition to the parent $d_{x^2-y^2}$-wave component in the absence
of SOC. The calculated total magnetic moment remains zero within
numerical accuracy throughout the strain and electric-field ranges
studied~\cite{cro-1}. The combination of metallicity, inequivalent antiparallel
magnetic sublattices, and zero net magnetic moment identifies the
perturbed state as a fully compensated ferrimagnetic metal.

In unperturbed monolayer $\mathrm{Cr_2O}$, symmetry relates the states
near $X$ and $Y$ and enforces cancellation of their opposite
Berry-curvature contributions. Uniaxial compression and an
out-of-plane electric field each lift this constraint, allowing a
finite intrinsic AHC. For compression along $x$ or an electric field
along $-z$, the AHC exhibits a positive peak followed by a negative
peak as the chemical potential increases [Fig.~\ref{ahc}]. Within the
same magnetic domain, switching the compression axis to $y$ or
reversing the electric field reverses the AHC and hence the sequence
of peak signs. This reversal is consistent with the interchange in
the relative energy ordering of the low-energy bands near $X$ and $Y$
[Fig.~\ref{band}].

In the TB model, strain and electric field enter through the same
layer-odd potential, whose sign controls the polarity of the AHC.
The first-principles results for monolayer $\mathrm{Cr_2O}$ corroborate
this symmetry-based prediction and demonstrate that piezo-Hall and
electro-Hall effects can coexist in a single altermagnetic material.

\textcolor[rgb]{0.00,0.00,1.00}{\textbf{Discussion and Conclusion.---}}
The polar magneto-optical Kerr and Faraday effects are governed by the finite-frequency antisymmetric optical conductivity, whose clean dc limit yields the intrinsic AHC. Both responses therefore obey the same magnetic symmetry constraints. In the undriven A-type tetragonal altermagnetic metal, this symmetry suppresses the polar Kerr and Faraday rotations. Either uniaxial strain or a perpendicular electric field lifts this constraint by generating a layer-odd potential, enabling finite rotations while preserving full magnetic compensation at half filling (see Figs. S1 and S2 of the Supplemental Material). These results demonstrate that strain-induced and electric-field-induced magneto-optical effects can coexist in the same 2D  A-type tetragonal altermagnetic metal.

In summary, we show that piezo-Hall and electro-Hall effects can
coexist in a 2D A-type tetragonal altermagnetic metal.
A TB model captures their common mechanism through a
layer-odd potential induced by either uniaxial strain or an
out-of-plane electric field. This potential lifts the symmetry-enforced
cancellation of the occupied-state Berry curvature, allowing a finite
AHC. First-principles calculations identify monolayer $\mathrm{Cr_2O}$
as a material realization of both effects. Within a fixed magnetic
domain, switching the compression axis from $x$ to $y$ or reversing
the electric field reverses the sign of the Hall response. These
findings highlight the potential of 2D altermagnets
for tunable spintronic devices.

\begin{acknowledgments}
This work was supported by the National Natural Science Foundation
of China (Grant No. 12674079). We are grateful to the Shanxi
Supercomputing Center of China for computational resources, and the
calculations were performed on TianHe-2.
\end{acknowledgments}


\begin{references}
\bibitem{anderson1952}
P. W. Anderson,
An Approximate Quantum Theory of the Antiferromagnetic Ground State,
Phys. Rev. \textbf{86}, 694 (1952).

\bibitem{tserkovnyak2005}
Y. Tserkovnyak, A. Brataas, G. E. W. Bauer, and B. I. Halperin,
Nonlocal magnetization dynamics in ferromagnetic heterostructures,
Rev. Mod. Phys. \textbf{77}, 1375 (2005).

\bibitem{baibich1988}
M. N. Baibich, J. M. Broto, A. Fert, F. Nguyen Van Dau, F. Petroff,
P. Etienne, G. Creuzet, A. Friederich, and J. Chazelas,
Giant Magnetoresistance of (001)Fe/(001)Cr Magnetic Superlattices,
Phys. Rev. Lett. \textbf{61}, 2472 (1988).

\bibitem{zutic2004}
I. \v{Z}uti\'c, J. Fabian, and S. Das Sarma,
Spintronics: Fundamentals and applications,
Rev. Mod. Phys. \textbf{76}, 323 (2004).

\bibitem{dieny2020}
B. Dieny \textit{et al.},
Opportunities and challenges for spintronics in the microelectronics
industry, Nat. Electron. \textbf{3}, 446 (2020).


\bibitem{q2}L. $\mathrm{\breve{S}}$mejkal, J. Sinova and T. Jungwirth, Beyond conventional ferromagnetism and antiferromagnetism: A phase with nonrelativistic spin and crystal rotation symmetry,  Phys. Rev. X \textbf{12}, 031042 (2022).


\bibitem{q3}L. Bai, W. Feng, S. Liu, L. $\mathrm{\breve{S}}$mejkal, Y. Mokrousov, and Y. Yao, Altermagnetism: Exploring New Frontiers in Magnetism and Spintronics, Adv. Funct. Mater.  \textbf{34}  2409327 (2024).

\bibitem{q4}H.-Y. Ma, M. L. Hu, N. N. Li, J. P. Liu, W.
Yao, J. F. Jia and J. W.  Liu, Multifunctional antiferromagnetic materials with giant piezomagnetism and noncollinear spin current, Nat. Commun. \textbf{12}, 2846 (2021).


\bibitem{q5}Y. Liu, S. D. Guo, Y. Li and C. C. Liu, Two-dimensional fully-compensated Ferrimagnetism, Phys. Rev. Lett. \textbf{134}, 116703 (2025).

\bibitem{q6}S. D. Guo, Valley polarization in two-dimensional zero-net-magnetization magnets, Appl. Phys. Lett. \textbf{126}, 080502 (2025).

 \bibitem{q7} M. $\breve{Z}$ic, K. Rode, N. Thiyagarajah, Y. C. Lau, D.  Betto, J. M. D. Coey, S. Sanvito,  K.  J. O'Shea  and  C. A. Ferguson, Designing a fully compensated half-metallic ferrimagnet, Phys. Rev. B \textbf{93}, 140202(R)  (2016).

  \bibitem{q8}H. A. Zhou, T. Xu, H. Bai and W. Jiang, Efficient Spintronics with Fully Compensated Ferrimagnets, J. Phys. Soc. Jpn. \textbf{90}, 081006 (2021).

\bibitem{liu2026symmetry}
Y. Liu, X. Chen, Y. Yu, J. Etxebarria, J. M. Perez-Mato, and Q. Liu,
Symmetry classification of magnetic orders using oriented spin space groups,
Nature \textbf{652}, 869 (2026).

\bibitem{li2026symmetry}
Y. Li, S. Zeng, Y. Yu, R. Xiong, Y.-J. Zhao, X. Chen, and Q. Liu,
Symmetry-guided prediction of magnetic-ordered ground states,
Phys. Rev. X \textbf{16}, 041053 (2026).

\bibitem{nagaosa2010}
N. Nagaosa, J. Sinova, S. Onoda, A. H. MacDonald, and N. P. Ong,
Anomalous Hall effect,
Rev. Mod. Phys. \textbf{82}, 1539 (2010).

\bibitem{wang2006}
X. Wang, J. R. Yates, I. Souza, and D. Vanderbilt,
\textit{Ab initio} calculation of the anomalous Hall conductivity by Wannier interpolation,
Phys. Rev. B \textbf{74}, 195118 (2006).


\bibitem{q22}S. Nakatsuji, N.  Kiyohara and T. Higo, Large anomalous Hall effect in a non-collinear antiferromagnet at room temperature,  Nature \textbf{527}, 212 (2015).

\bibitem{q23}L. $\mathrm{\breve{S}}$mejkal,  A. H. MacDonald, J. Sinova et al.,  Anomalous Hall antiferromagnets,  Nat.  Rev.  Mater.  \textbf{7}, 482 (2022).

\bibitem{q24}H. Chen, Q.  Niu and A. H. MacDonald, Anomalous Hall Effect Arising from Noncollinear Antiferromagnetism, Phys. Rev. Lett. \textbf{112}, 017205 (2014).


\bibitem{q10}M. Hu, X. Cheng, Z. Huang and J. Liu, Catalog of C-Paired Spin-Momentum Locking in Antiferromagnetic Systems, Phys. Rev. X \textbf{15}, 021083 (2025).

\bibitem{q11}K. Takahashi, C. R. W. Steward, M. Ogata,  R. M. Fernandes and J. Schmalian, Elasto-Hall conductivity and the anomalous Hall effect in altermagnets, Phys. Rev. B \textbf{111}, 184408  (2025).

 \bibitem{q12}S. D. Guo, S. H. Zhang and F. R. Fan, Piezo-Hall effect in $\mathrm{RbCr_2Se_2O}$, arXiv:2609.33026 (2026).

\bibitem{q12-1}S.-D. Guo, S.-H. Zhang, and B. Zhang,
Hidden piezo-Hall effect,
arXiv:2610.26293 (2026).


\bibitem{xiao2010}
D. Xiao, M.-C. Chang, and Q. Niu,
Berry phase effects on electronic properties,
Rev. Mod. Phys. \textbf{82}, 1959 (2010).



\bibitem{cro}
X. Zhang, P. Jiang, L.-Y. Xu, L. Wang, L. Liu, H.-M. Huang,
T. Cao, and Y.-L. Li,
Giant Spin Splitting and Anisotropic Spin Polarization in 2D
Altermagnet Cr$_2$O,
Nano Lett. \textbf{25}, 16547 (2025).

\bibitem{cro-1}S.-D. Guo, Q. Luo, S.-H. Zhang, and P. Jiang,
External field induced transition from altermagnetic metal to fully
compensated ferrimagnetic metal in monolayer Cr$_2$O,
Phys. Rev. B \textbf{113} 064408 (2026).

\bibitem{yu2026findspingroup}
Y. Yu, X. Chen, Y. Zhu, Y. Li, R. Xiong, J. Li, Y. Liu, and Q. Liu,
Identifying oriented spin space groups and related physical properties
using an online platform FINDSPINGROUP,
Natl. Sci. Rev. (2026), doi:10.1093/nsr/nwag614.

\end{references}
\end{document}